%% file: main.tex
\documentclass[journal]{IEEEtran}
\usepackage[utf8]{inputenc}
\usepackage{amsmath,amsfonts}
\usepackage[noend]{algorithmic}
\usepackage{algorithm}
\usepackage{array}
\usepackage[caption=false,font=normalsize,labelfont=sf,textfont=sf]{subfig}
\usepackage{textcomp}
\usepackage{stfloats}
\usepackage{url}
\usepackage{verbatim}
\usepackage{graphicx}
\usepackage{cite}
\usepackage{bm}
\usepackage{booktabs}
\usepackage{xcolor}
\usepackage{tikz}
\usepackage{microtype}
\usetikzlibrary{arrows.meta,calc}
\usepackage{xspace}
\newcommand{\method}{MeshAlign\xspace}

\AtBeginDocument{%
  \setlength{\abovedisplayskip}{3pt plus 1pt minus 1pt}%
  \setlength{\belowdisplayskip}{3pt plus 1pt minus 1pt}%
  \setlength{\abovedisplayshortskip}{0pt plus 1pt}%
  \setlength{\belowdisplayshortskip}{2pt plus 1pt minus 1pt}}

\usepackage{etoolbox}
\makeatletter
\newlength{\botfloatsep}
\patchcmd{\@cflb}{\textfloatsep}{\botfloatsep}{}{}
\makeatother
  
\usepackage[hidelinks]{hyperref}
\begin{document}

\title{Reducing Photonic Accelerator Reprogramming by Aligning Consecutive Matrix Decompositions}

\author{
Ali Suvizi,
Srinija Ramichetty,
Ege Dogan,
Ilgaz Kuscu,
Suresh Subramaniam,
and Guru Venkataramani%
\thanks{The authors are with the Department of Electrical
and Computer Engineering, The George Washington University,
Washington, DC 20052, USA
(e-mail: \{ali.suvizi, sramichetty9, ege.dogan,
ilgazk, suresh, guruv\}@gwu.edu).}
}


\maketitle
\begin{abstract}
Photonic accelerators can perform a matrix--vector multiplication (MVM) in nanoseconds using a mesh of Mach--Zehnder interferometers (MZIs). However, in wireless multiple-input multiple-output (MIMO) and radar processing, matrices change frequently, requiring repeated mesh reconfiguration. Programming a new matrix may involve updating hundreds of thermo-optic phase shifters through a limited number of electrical drivers. With each phase shifter taking microseconds to settle, reconfiguration can dominate execution time.
We observe that when singular values repeat, equivalent decompositions of the same matrix can produce different phase-shifter settings. Selecting each decomposition independently can therefore cause substantial reprogramming even when consecutive matrices differ only slightly.
We present \method, a compilation algorithm that uses a closed-form transformation to align consecutive singular value decompositions (SVDs), reducing both the number and magnitude of phase-shifter updates while preserving the target matrix to numerical precision without modifying the optical hardware.
We evaluate \method using an extension of Hewlett Packard Labs' BYOD simulator within the Structural Simulation Toolkit (SST), processing 128 successive MIMO channel matrices generated from DeepMIMO.
Compared with canonical SVD, which selects each decomposition independently using a fixed convention, \method reduces the average number of phase shifters updated per matrix from 403 to 219 out of 512 and the total phase change by 90.8\%.
With 16 and 128 programming drivers, \method achieves execution speedups of 4.46$\times$ and 1.55$\times$ and reduces modeled photonic-side energy by 77.8\% and 36.0\%, respectively.
\end{abstract}


\input{1.Introduction}

\input{2.Motivation}

\input{3.Method}

\input{4.Architecture}

\input{5.Evaluation}

\input{6.Conclusion}

\bibliographystyle{IEEEtran}
\bibliography{refs}

\end{document}

%% file: 1.Introduction.tex
\section{Introduction}
\label{sec:introduction}

\IEEEPARstart{M}{atrix} operations are fundamental to deep neural network (DNN) inference, radar processing, and multiple-input multiple-output (MIMO) wireless signal processing.
Growing DNN models and latency-sensitive inference applications demand high-throughput, low-latency, and energy-efficient computation~\cite{suvizi2024exploring, suvizi2026swift}. Similar requirements arise in real-time radar and MIMO
workloads.
This has motivated growing interest in photonic accelerators, which exploit the parallelism and fast propagation of light to accelerate matrix operations.
Hybrid digital--photonic accelerators have been proposed for energy-efficient Transformer processing~\cite{lightening2024} and MIMO~\cite{hsueh2024}.
A common optical hardware component is the photonic mesh, a programmable grid of Mach--Zehnder interferometers (MZIs) that implements linear transformations through optical interference. Once programmed, a mesh computes a matrix--vector multiplication (MVM) as light propagates through it, in nanoseconds~\cite{clements2016}.

A mesh delivers this speed only after it is programmed, which is inherently slow. To program a mesh, we set its thermo-optic phase shifters, small heaters whose temperature sets the optical phase in each MZI~\cite{jacques2019}. 
A mesh has hundreds of phase shifters, but they are set through a limited number $D$ of electrical drivers (DAC channels)~\cite{zanetto2023,li2026}. The mesh is therefore updated in rounds of at most $D$ phase shifters, and each round waits microseconds for heaters to settle.
The set of all phase-shifter settings that realize one matrix is the mesh's \emph{configuration}.
How often the configuration must change depends on the application in hand. 
DNN-based applications, such as vehicle detection and tracking~\cite{sekula2025move, rashidi2026conditional}, repeatedly process input data using trained neural network models. In weight-stationary DNN accelerators, one configuration is reused across many input vectors~\cite{adept2023}, so its programming cost is amortized. 
In MIMO and radar processing, by contrast, the matrix itself changes over time; wireless channel matrices, for example, evolve as users and surrounding objects move, so the mesh must be reconfigured for every new matrix. Experimental photonic RF processors have reported weight-update rates of up to 305\,Hz~\cite{zhang2024rf}, highlighting the challenge of frequent reconfiguration.
All of these dominate the total execution time. Although memory access, data staging, and digital post-processing also contribute, phase-shifter programming accounts for 89--99\% of total latency in the evaluated accelerator when each matrix is compiled independently (16.7\,$\mu$s with one driver per phase shifter and 212\,$\mu$s with 16 drivers), far exceeding optical computation (2.1\,ns, under 0.02\%) and configuration delivery (34\,ns, under 0.2\%). Because heaters draw nearly constant power to hold their phases, longer programming also means more energy. As a result, current photonic accelerators lose much of their speed advantage when matrices change frequently.

We observe that part of this reconfiguration time, and the energy it costs, comes from how each matrix is compiled.
In our approach, each matrix is decomposed using singular value decomposition (SVD) and mapped to phase-shifter settings. When singular values repeat, multiple equivalent decompositions can represent the same matrix but produce different phase settings. 
Existing compilation picks one without considering the configuration already on the mesh, either as returned by a standard SVD routine (independent compilation) or by a fixed convention (canonical compilation). Consecutive matrices can therefore produce very different configurations, causing phase-shifter updates that the computation does not need. \method instead aligns consecutive decompositions to reduce the number and magnitude of phase-shifter updates.
In summary, the key contributions of our paper are:
\begin{itemize}
\item \textbf{\method:} We propose a new closed-form compilation algorithm that aligns each decomposition with the previous one, reducing the number and size of phase changes.
\item \textbf{State-aware reconfiguration:} We design a programming controller that exploits previously programmed state to skip unchanged phase shifters, reducing reconfiguration latency and energy consumption.
\item \textbf{Optimized accelerator architecture:} We integrate double-buffered configuration staging, operand prefetching, and credit-based memory scheduling to overlap data movement with photonic programming, complemented by compact configuration delivery and improved phase quantization.
\item \textbf{Speedup:} \method achieves 4.46$\times$ and 1.55$\times$ speedups over canonical compilation at 16 and 128 drivers, and with 128 drivers matches the 512-driver baselines, as evaluated using the Structural Simulation Toolkit (SST).
\end{itemize}

%% file: 2.Motivation.tex
\section{Background and Motivation}\label{sec:bg}

An MZI consists of two 50:50 couplers and programmable phases \(2\theta\) and \(\phi\), which control optical interference through the \(2{\times}2\) transfer matrix~\cite{clements2016}
\begin{equation}
T(\theta,\phi)=\begin{bmatrix} e^{i\phi}\cos\theta & -\sin\theta\\ e^{i\phi}\sin\theta & \cos\theta\end{bmatrix}.
\label{eq:mzi}
\end{equation}
A rectangular mesh of $N(N{-}1)/2$ MZIs plus a column of output phases realizes any $N{\times}N$ unitary matrix~\cite{clements2016}.  
A general matrix is therefore realized through its SVD, $W=U\Sigma V^{T}$, where $U$ and $V$ are orthogonal, and $\Sigma$ is diagonal: a mesh for $V^{T}$, a column of amplitude modulators that apply the singular values in $\Sigma$, and a mesh for $U$. 
A compiler maps each matrix onto the mesh, computes the SVD, decomposes each orthogonal factor into MZI phases, and quantizes each phase to a control code.

A $16{\times}16$ photonic matrix processor has two 120-MZI meshes, each with 256 phase shifters, and 16 amplitude modulators~\cite{kita2022}. When the matrix changes, every phase shifter whose code differs must be driven to its new value and allowed to settle
before its driver can serve the next one.
Driver count $D$ is a design choice, since each DAC channel costs area and power; controllers offer 16 to 128 channels per chip and may time-multiplex them across phase shifters~\cite{ltc2668,li2026,zanetto2023}.
With 512 phase shifters but only $D$ drivers, programming time depends on the number of phase shifters requiring updates and the magnitude of each phase change. A thermo-optic phase shifter approaches its new phase gradually~\cite{jacques2019}, so a larger phase change takes longer to settle within a fixed absolute tolerance
(Section~\ref{sec:arch} models this time).
Exploiting flexibility in data representation to reduce hardware activity has been investigated in digital interconnects, where code reordering reduces switching activity without altering the conveyed
information~\cite{adelkhani2025lpcr}.
A similar opportunity exists in photonic computing through
the selection of equivalent matrix decompositions.

Beyond weight-stationary reuse~\cite{adept2023} and architectures that avoid static weights~\cite{lightening2024}, control electronics and mesh programming methods reduce the cost of each update~\cite{zanetto2023}. Banerjee~\cite{banerjee2021} searches for equivalent SVD sign choices, with simulated annealing, to lower the phases of a single configuration for power and robustness.
Consistent singular-vector tracking along matrix sequences has been studied in signal processing~\cite{browne2006}, but not to reduce hardware programming. 
Prior photonic work lowers the cost of each update or optimizes each configuration in isolation; none chooses the next configuration based on the one already programmed. \emph{\textbf{\method} fills this gap, and our driver-limited programming model measures how much of the critical path it removes.}

%% file: 3.Method.tex
\section{\method}\label{sec:method}

\begin{figure*}[t]
    \centering
    \includegraphics[width=\textwidth]{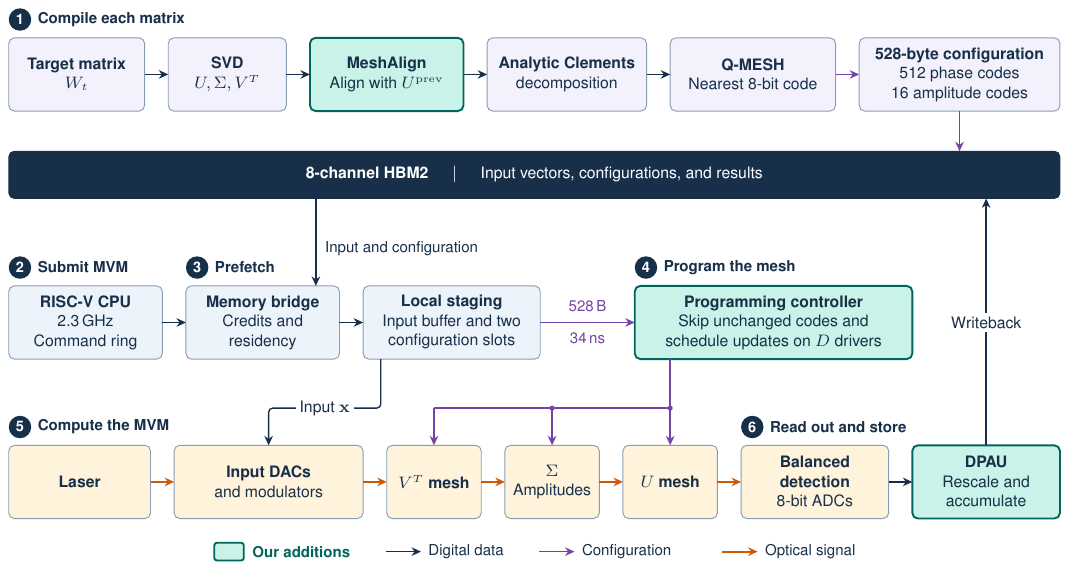}
    \caption{Evaluated hybrid digital--photonic accelerator and MVM
    execution flow. (1)~The compiler aligns each new SVD with the
    stored $U^{\mathrm{prev}}$ using \method and stores the resulting
    528-byte configuration in HBM2.
    (2)~The CPU submits an MVM command.
    (3)~The memory bridge prefetches the input vector and
    configuration into local staging buffers.
    (4)~The programming controller schedules only changed
    phase-shifter updates across $D$ drivers.
    (5)~The input is modulated onto light that propagates through
    the photonic meshes and amplitude modulators.
    (6)~The outputs are digitized, rescaled, and accumulated by
    the DPAU before writeback to HBM2.
    Teal blocks indicate our additions to the baseline architecture.}
    \label{fig:arch}
\end{figure*}

\begin{algorithm}[b]
\caption{\method alignment step for a new matrix $W_t$}
\label{alg:align}
\begin{algorithmic}[1]
\REQUIRE $W_t$; $U^{\mathrm{prev}}$ stored from $W_{t-1}$; tolerance $\delta$
\ENSURE factors of $W_t$ aligned to $U^{\mathrm{prev}}$
\STATE $U,\Sigma,V \leftarrow \mathrm{SVD}(W_t)$
\IF[$t=0$: no $U^{\mathrm{prev}}$, SVD kept as is]{$t>0$}
  \FOR{$k=0,2,\dots,N{-}2$}
    \IF{$|\sigma_k-\sigma_{k+1}|\le\delta\sigma_0$ \AND $\sigma_{k+1}>\delta\sigma_0$}
      \STATE $P\Lambda Q^{T} \leftarrow \mathrm{SVD}(U_k^{T}U_k^{\mathrm{prev}})$
      \STATE $R^{*} \leftarrow PQ^{T}$;\; $U_k \leftarrow U_kR^{*}$;\; $V_k \leftarrow V_kR^{*}$
    \ENDIF
  \ENDFOR
\ENDIF
\STATE $U^{\mathrm{prev}} \leftarrow U$ \COMMENT{reference for $W_{t+1}$}
\RETURN $U,\Sigma,V$ to the Clements decomposition
\end{algorithmic}
\end{algorithm}

In this section, we design \method, a state-aware matrix programming approach that reduces photonic reconfiguration overhead. The matrix-to-photonic compiler generates control codes through SVD, Clements decomposition, and quantization. \method leverages the previously programmed state during SVD to reduce both the number and magnitude of phase-shifter updates while preserving the target matrix. The phase-programming controller identifies changed phase codes and schedules updates across the $D$ drivers.

In $W=U\Sigma V^{T}$, the columns $u_k$ of $U$ and $v_k$ of $V$ are the singular vectors that match the singular values $\sigma_0\ge\sigma_1\ge\dots$ in $\Sigma$.
A distinct nonzero singular value determines its singular vectors up to a simultaneous sign change. When $\sigma_k=\sigma_{k+1}=s$, corresponding singular vectors can rotate jointly without altering the matrix. Rotating both $U_k=[u_k,u_{k+1}]$ and $V_k=[v_k,v_{k+1}]$ by any $2{\times}2$ rotation $R$ ( $R^{T}R=I$) leaves the matrix unchanged, so each $R$ gives an equivalent decomposition:
\begin{equation}
(U_kR)\,(sI)\,(V_kR)^{T} = s\,U_kRR^{T}V_k^{T} = U_k\,(sI)\,V_k^{T}.
\label{eq:equiv}
\end{equation}
Independent compilation lets the SVD solver pick $R$ arbitrarily, without regard to the configuration already programmed; this arbitrary choice is the avoidable part of reconfiguration overhead.
\method replaces this arbitrary choice with the rotation that keeps each repeated pair closest to the stored singular vectors $U^{\mathrm{prev}}$, measured by the Frobenius distance:
\begin{equation}
R^{*}=\arg\min_{R^{T}R=I}\bigl\|U_kR-U_k^{\mathrm{prev}}\bigr\|_F = PQ^{T},
\label{eq:proc}
\end{equation}
where $P\Lambda Q^{T}$ is the SVD of the $2{\times}2$ matrix $U_k^{T}U_k^{\mathrm{prev}}$, the closed-form Procrustes solution~\cite{schonemann1966}. 
We build Algorithm~\ref{alg:align} around this rule: for each pair of repeated singular values, it computes one $2{\times}2$ SVD, rotates the pair toward its previous singular vectors, and applies the same rotation to both factors as in~\eqref{eq:equiv}, so the matrix is unchanged. 
It checks adjacent pairs $(k,k{+}1)$ with even $k$, the pattern of complex matrices in real-valued form, where each pair's rotation is the free phase $e^{i\alpha}$ of one complex singular vector; it treats a pair as repeated when its singular values agree within a relative tolerance $\delta$, and stores the aligned $U$ for the next matrix.
The rotation changes $W_t$ by at most a relative $\delta=10^{-12}$, well above double-precision rounding; in our trace, the rebuilt matrix differs from $W_t$ by a relative Frobenius error below $10^{-14}$ before quantization.
For consecutive matrices with similar singular subspaces, aligning singular vectors preserves more phase codes (DAC settings) and reduces settling time through smaller phase changes, lowering the programming work per reconfiguration across $D$ drivers.
For unrelated matrices, aligned decomposition still reproduces $W_t$ exactly, but savings are not guaranteed. \method aligns vectors with repeated singular values, not phase codes directly. It stores only previous $N{\times}N$ left singular-vector matrix $U$ and performs at most $N/2$ small $2{\times}2$ SVDs per matrix, independent of driver design. 

%% file: 4.Architecture.tex
\section{Architecture and Methodology}\label{sec:arch}

Fig.~\ref{fig:arch} illustrates the evaluated hybrid
digital--photonic accelerator and its execution flow.
We model the photonic accelerator using an extended version
of BYOD~\cite{byod2025} within the Structural Simulation
Toolkit (SST). Table~\ref{tab:config} summarizes the system
configuration. In addition to state-aware reconfiguration,
the architecture incorporates digital optimizations to
overlap memory access and configuration delivery with
photonic programming. We describe these components following
the six stages shown in Fig.~\ref{fig:arch}.
\begin{table}[t]
\centering
\caption{Simulated System Configuration}\label{tab:config}
\vspace{-2mm}
\footnotesize
\setlength{\tabcolsep}{3pt}
\begin{tabular}{@{}l>{\raggedright\arraybackslash}p{0.75\columnwidth}@{}}
\toprule
Host & RISC-V core, 2.3\,GHz; command and completion rings \\
Memory & HBM2, 8 channels, 32\,B transactions \\
Bridge & Dual prefetch; per-class credits; state residency \\
Staging & 4-entry input buffer; double-buffered configuration slots \\
Configuration & 528 eight-bit codes (512 phases, 16 amplitudes); 34\,ns delivery \\
Compiler & SVD, \method, analytic Clements, Q-MESH quantization \\
Mesh & $16{\times}16$ SVD mapping, $2{\times}120$ MZIs, $\phi(c)=2\pi(c/255)^2$ \\
Programming & $D\in\{16,128,512\}$ drivers; unchanged codes skipped; Eqs.~\eqref{eq:task}--\eqref{eq:ready} \\
Readout & Balanced photodetectors, 8-bit ADCs, DPAU \\
Workload & 128 DeepMIMO channels, $8{\times}8$ complex as $16{\times}16$ real \\
\bottomrule
\end{tabular}
\vspace{-4mm}
\end{table}
A 2.3\,GHz RISC-V core issues each MVM as a command through a command ring and collects results from a completion ring, so it can queue upcoming commands while the accelerator works.

A digital memory-to-accelerator bridge stages operands from 8-channel HBM2 in local buffers near the photonic core: a 4-entry input buffer and two configuration slots, so the next configuration is fetched while the current one is being programmed. Dual prefetch issues the input and configuration reads of queued commands before they are needed, overlapping HBM2 latency with programming and optical computation.

Inputs and configurations compete for HBM2; per-class credits bound the outstanding requests of each traffic class, so that no class monopolizes the bridge. If a command uses the matrix already programmed, the bridge skips its configuration entirely; in our MIMO workload, every MVM uses a new matrix, so all 128 are programmed.

Each configuration is packed as 528 eight-bit codes (512 phases and 16 amplitudes), 87.5\% smaller than one 64-bit field per value, with no loss beyond quantization. A delivery interface sends it to the programming controller in 34 cycles at 1\,GHz (34\,ns), modeled at a finite rate rather than as an instantaneous write, and it stays below 0.2\% of the latency of one MVM. Codes map to phase as $\phi(c)=2\pi(c/255)^2$.

The controller compares each incoming code with the stored one and schedules an update only when it changes.
We model controllers that keep a driver until its phase shifter settles, as in heater tuning loops that wait after every DAC write~\cite{robinson2025}, so that each phase can be verified and corrected for fabrication variation and thermal crosstalk~\cite{jacques2019} before the driver is reused; between updates, each heater keeps its drive in a sample-and-hold state~\cite{zanetto2023}.
A heater settles like an RC circuit: after a phase change $\Delta\phi_i$ (difference of old and new phases), its remaining error decays as $|\Delta\phi_i|e^{-t/\tau}$, where $\tau$ is the thermal time constant. It is considered settled once this error falls below a tolerance $\epsilon$, which takes
\begin{equation}
t_i = t_{\mathrm{iss}} + \tau\ln\!\bigl(|\Delta\phi_i|/\epsilon\bigr)\quad\text{if } |\Delta\phi_i|>\epsilon,\ \text{else } t_{\mathrm{iss}},
\label{eq:task}
\end{equation}
where $t_{\mathrm{iss}}$ is the issue time. Updates are assigned longest first to the least-busy driver, and with $S_d$ updates on driver $d$, programming completes, and the mesh is ready after
\begin{equation}
T_{\mathrm{ready}} = T_{\mathrm{disp}} +
\max_{1\leq d\leq D}
\left(\sum_{i\in S_d} t_i\right),
\label{eq:ready}
\end{equation}
where $T_{\mathrm{disp}}$ is a fixed dispatch overhead.

Once the mesh is ready, modulated inputs pass through it and are read by balanced photodetectors and 8-bit ADCs. A digital photonic accumulation unit (DPAU) rescales outputs and accumulates partial results of tiled matrices locally, instead of writing each partial vector back to memory.

The compiler maps each matrix through SVD, \method, Clements decomposition, and quantization (Fig.~\ref{fig:arch}). An analytic Clements solution replaces iterative nulling and cuts compilation time by about 63\%. Q-MESH quantization maps each phase to the nearest 8-bit code instead of rounding down, which lowers the mean matrix error from about 9.5\% to about 3\%.

We use 128 successive $8{\times}8$ complex channel matrices generated from the DeepMIMO~\cite{deepmimo2019} ray-traced scenario \texttt{city\_10\_florida\_villa\_2gp} (one base station and one receiver) at 3.5\,GHz, by Doppler evolution at 15\,m/s sampled every 10\,$\mu$s; consecutive matrices differ by 0.24\% on average in relative Frobenius norm. Each is embedded as a $16{\times}16$ real matrix, and a fixed input vector isolates reprogramming.

We evaluate conventional and \method matrix-to-photonic compilers using same phase-programming controller and driver count, ensuring that performance gains arise solely from fewer phase-shifter updates and shorter settling times.
We use $\tau{=}2.2\,\mu$s, the measured thermal time constant of a doped-silicon phase shifter~\cite{jacques2019}, so a full-range change settles in 14.2\,$\mu$s; the remaining parameters are modeling assumptions: $t_{\mathrm{iss}}{=}7.8$\,ns (a 128\,MS/s update rate), $\epsilon{=}0.01$\,rad (below one 8-bit phase step over nearly the whole range), and $T_{\mathrm{disp}}{=}2.56\,\mu$s. We evaluate $D=16$ and $128$ (32 and 4 phase shifters per driver), matching commercial and photonic-specific DAC channel counts~\cite{ltc2668,li2026}, and $D=512$, one driver per phase shifter, as the high-parallelism limit.

\emph{Independent SVD} uses each decomposition as returned. \emph{Canonical SVD} applies a fixed convention: for each repeated pair, it builds two reference vectors from coordinates on which the pair carries the most weight (largest diagonal entries of $P_k=U_kU_k^{T}$, ties by index), orthonormalizes them by Gram--Schmidt with nonnegative pivot entries into $B_k$, and applies $R=U_k^{T}B_k$ to both $U_k$ and $V_k$. Neither Independent SVD nor Canonical SVD considers the previous matrix. \emph{\method} applies Algorithm~\ref{alg:align}.
Reported times exclude compilation, which takes about 11\,ms per matrix in our software with or without \method.
Every run completes all 128 MVMs, and each method's ADC outputs match its own reference exactly.

We report photonic-side energy using a component-level model accounting for input and weight DACs, laser operation, holding energy of all 512 phase shifters over simulated time, photodetection, and ADCs. Each  phase shifter holding phase $\phi$ draws $(\phi/\pi)P_\pi$, with $P_\pi{=}22.8$\,mW measured for same device as $\tau$~\cite{jacques2019}. We exclude the CPU, memory, bridge, configuration delivery, DPAU, and dynamic reprogramming energy.

%% file: 5.Evaluation.tex
\section{Evaluation}\label{sec:results}

\begin{figure}[t]
\centering
\includegraphics[width=\columnwidth]{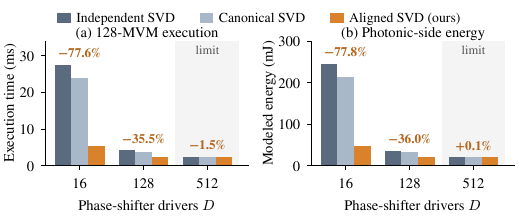}
\caption{Results for 128 MVMs, each with a new matrix. (a) Simulated execution time. (b) Modeled photonic-side energy. Aligned SVD is \method; labels give its change relative to canonical SVD (negative: lower).}
\label{fig:results}
\end{figure}

With $D=16$ drivers (Fig.~\ref{fig:results}(a)), canonical SVD improves on independent SVD by only 13.2\% (27.54 to 23.90\,ms), while \method reaches 5.36\,ms (77.6\% below canonical and 80.5\% below independent). At $D=128$, \method takes 2.39\,ms versus 3.70\,ms (canonical) and 4.19\,ms (independent), reducing canonical execution time by 35.5\% through fewer sequential updates.
At $D=512$, all three take 2.36--2.40\,ms (\method 1.5\% below canonical), as latency is governed by the longest settling update rather than cumulative programming work.

\begin{table}[t]
\centering
\caption{Phase Changes and Programming Time}\label{tab:work}
\footnotesize
\setlength{\tabcolsep}{4pt}
\begin{tabular}{@{}lrrr@{}}
\toprule
Mean per new matrix (127 changes) & Independent & Canonical & \method \\
\midrule
Phase shifters changed (of 512) & 430.7 & 403.0 & \textbf{218.9} \\
Total phase change (rad) & 490.6 & 393.4 & \textbf{36.2} \\
\midrule
Programming time, $D=16$ ($\mu$s) & 212.2 & 183.6 & \textbf{37.6} \\
Programming time, $D=128$ ($\mu$s) & 30.7 & 26.8 & \textbf{16.5} \\
Programming time, $D=512$ ($\mu$s) & 16.7 & 16.7 & \textbf{16.5} \\
\bottomrule
\end{tabular}
\end{table}

Table~\ref{tab:work} shows Canonical SVD still changes 403 of 512 phase shifters per new matrix; \method changes 219, 45.7\% fewer, and cuts the total phase change the controller must settle by 90.8\%. Programming time (Eqs.~\eqref{eq:task}--\eqref{eq:ready}) therefore falls 79.5\% and 38.6\% relative to canonical at $D=16$ and $128$, tracking the execution-time reductions, and \method's simulated time per MVM at $D=16$ (41.9\,$\mu$s) is close to its mean programming time (37.6\,$\mu$s), so programming dominates the critical path. 
With \method, the mean programming time at $D=128$ is nearly identical to $D=512$ (16.5\,$\mu$s), indicating that the critical path approaches its limit under our programming model: the dispatch overhead plus the single longest update. Additional parallelism provides little benefit, whereas both baselines require $D=512$ to approach this limit.

\textbf{Energy.} Modeled photonic-side energy tracks execution time almost exactly (Fig.~\ref{fig:results}(b); \method-to-independent ratio 0.19 for both at $D=16$), because the photonic components draw power for a shorter time. 
\method reduces energy from 246.1 to 47.5\,mJ at $D=16$ and from 36.3 to 20.5\,mJ at $D=128$ relative to independent SVD, and by 77.8\% and 36.0\% over canonical SVD. 
These gains come from reduced driver contention and shorter programming, not lower heater power; at $D=512$, slightly larger
held phases increase total energy by 0.1\% over canonical SVD, indicating that phase magnitude becomes more consequential when driver contention is eliminated.
\method scales to longer MIMO channel-matrix sequences and multiple receivers. For 1,024 successive channel matrices, it reduces execution time by 79.6\% and 37.2\% over canonical SVD with $D=16$ and $128$ drivers, respectively. Across five channel-matrix sequences corresponding to different receivers in the same DeepMIMO scenario, the reduction at $D=16$ averages 76.2\%.

%% file: 6.Conclusion.tex
\section{Conclusion and Future Work}\label{sec:disc}

Optical mesh reconfiguration can dominate photonic execution: with 16 drivers, configuration readiness takes $212.2$\,$\mu$s, approximately $10^5\times$ longer than a $2.1$\,ns $16{\times}16$ optical MVM. \method makes equivalent-decomposition selection an architectural lever: aligning consecutive decompositions with a few $2{\times}2$ SVDs cuts roughly half the phase-shifter updates and most phase movement, letting 128 drivers match 512. Outperforming canonical SVD underscores previous-state awareness; 
\method helps most with complex-valued matrices, repeated singular values, frequent matrix changes, and limited drivers. Future work will investigate scalability to larger and tiled photonic meshes, extend the evaluation to radar, adaptive signal processing, and dynamic AI workloads, and explore predictive compilation that considers future matrices to minimize cumulative hardware reconfiguration costs.